\documentclass[conference]{IEEEtran}
\usepackage{graphicx}
\usepackage{amstext}
\usepackage{algorithm}
\usepackage{algorithmic}
\usepackage{mathrsfs}
\usepackage{amssymb}
\usepackage{amsmath}
\usepackage{bm}
\allowdisplaybreaks[4]
\usepackage{epstopdf}
\usepackage{multicol}
\usepackage{stfloats}
\usepackage{url}
\usepackage{color}
\usepackage{enumerate}
\usepackage{breqn}
\usepackage{bbm}
\usepackage{cite}
\usepackage{caption}
\usepackage{enumitem}
\usepackage{array}
\usepackage{comment}
\usepackage{subcaption}
\ifCLASSINFOpdf
\else
\fi
\newcommand\blfootnote[1]{%
  \begingroup
  \renewcommand\thefootnote{}\footnote{#1}%
  \addtocounter{footnote}{-1}%
  \endgroup
}

\begin{document}

\title{On the Impact of Quantum-Safe Authentication for Safety-Critical V2X Communications}

\author{\IEEEauthorblockN{Muzamil Raheman Shaik, Muhammad Baqer Mollah, Yunpeng Zhang, and Kyu In Lee}
\IEEEauthorblockA{Department of Information Science Technology, University of Houston, TX 77204 USA \\
Emails: \{mshaik8, mmollah, yzhang119, klee49\}@uh.edu}
        }

\maketitle

\begin{abstract}
    As connected and autonomous vehicles increasingly rely on 5G New Radio Vehicle-to-Everything (5G NR-V2X) direct sidelink communications for safety applications, transitioning to Post-Quantum Cryptography (PQC) is important to protect vehicular networks against potential future threats posed by quantum computers. However, PQC-based quantum-safe digital signatures introduce additional message payload overhead that may adversely affect communication reliability and timeliness, particularly in high-density vehicular scenarios. To this end, in this paper, we evaluate the impact of quantum-safe digital signature overhead on Basic Safety Messages (BSMs) dissemination in a highway scenario with varying vehicle densities. Specifically, we evaluate classical ECDSA P-256 with two lattice-based schemes, namely FN-DSA-512 (Falcon-512), selected by NIST for standardization, and ML-DSA-44 (CRYSTALS-Dilithium2), standardized under NIST FIPS 204. And, for this evaluation, we focus on three key performance metrics, including Packet Reception Ratio (PRR), Packet Inter-Reception (PIR) time, and Radio Link Control (RLC) latency, to present how different signature payload sizes affect message delivery reliability and timeliness under varying traffic densities. Finally, the results provide a comparative assessment of classical and post-quantum signature schemes that highlights the trade-offs between quantum-safe authentication and communication performance to offer practical insights into the integration and selection of PQC digital signatures for future connected and autonomous vehicles. \blfootnote{This paper has been accepted for presentation at 2027 IEEE 45th International Conference on Consumer Electronics (ICCE), Las Vegas, NV, USA.}
\end{abstract}

\begin{IEEEkeywords}
    connected and autonomous vehicles, basic safety messages, cyber security, quantum-safe security, post-quantum cryptography.
    \vspace{-1.36em}
\end{IEEEkeywords}


\section{Introduction}
    \blfootnote{\copyright 2027 IEEE. Personal use of this material is permitted. Permission from IEEE must be obtained for all other uses, in any current or future media, including reprinting/republishing this material for advertising or promotional purposes, creating new collective works, for resale or redistribution to servers or lists, or reuse of any copyrighted component of this work in other works.} The rapid evolution of modern consumer vehicles toward connected and autonomous vehicles (CAVs) is transforming traditional transportation systems, with Vehicle-to-Everything (V2X) communication enabling vehicles to extend their onboard sensing capabilities beyond line-of-sight \cite{amaral2025cooperative,mollah2024mmwave,ali2025vehicles}. In accordance with established automotive standards, such as SAE J2735 \cite{sae_j2735}, vehicles broadcast periodic Basic Safety Messages (BSMs) at a high frequency (commonly at a rate of 10 Hz). Specifically, these safety beacons transmit real-time kinematics, including position, velocity, heading, and braking status, to surrounding vehicles to enable critical safety applications such as forward collision warning, emergency electronic brake light, and cooperative adaptive cruise control. 
    
    Typically, to protect BSMs against spoofing and tampering, vehicular security systems use digital signatures based on Public Key Cryptography (PKC). At present, V2X security mechanisms primarily rely on classical elliptic curve cryptography (ECC), with the Elliptic Curve Digital Signature Algorithm (ECDSA) using the P-256 curve (ECDSA P-256) serving as a widely adopted digital signature scheme. However, future fault-tolerant quantum computers could threaten classical PKC. Specifically, Shor's algorithm could compromise ECDSA by solving the underlying Elliptic Curve Discrete Logarithm Problem \cite{zaheer2025quantum,del2024cybersecurity,xu2023post,misc1}. To address this threat, the National Institute of Standards and Technology (NIST) has introduced new Post-Quantum Cryptography (PQC) standards for digital signatures designed to resist quantum attacks.

    Although PQC protects against quantum attacks, adopting quantum-safe authentication introduces additional communication overhead. Classical ECDSA using the P-256 curve produces relatively small signatures that result in a signed BSM size of approximately $300$ bytes, including security overhead. In comparison, lattice-based PQC algorithms generate much larger signatures, increasing the overall message size. For example, FN-DSA-512 (Falcon-512) \cite{fouque2018falcon,alagic2024status} results in a signed BSM size of approximately $900$ bytes, while ML-DSA-44 (CRYSTALS-Dilithium2) \cite{dang2024module} increases it to approximately $2,720$ bytes. This increases the signed BSM size to more than nine times that of the classical ECDSA baseline.

    In 5G NR-V2X direct communication \cite{hajisami2025tutorial}, vehicles use PC5 Mode 2, where radio resources are selected autonomously without centralized base station scheduling. As a result, transmitting BSMs with larger PQC payloads over the sidelink can increase channel congestion, packet collisions, and communication delays. However, many automotive safety applications require reliable and low-latency communication, with some operating under latency requirements of less than $100$ ms. Therefore, the additional communication overhead introduced by PQC could reduce packet delivery reliability and increase transmission delays, potentially affecting the performance of safety-critical applications and compromising road safety.
    
    Existing studies mainly focus on evaluating the computational performance of PQC schemes on embedded automotive systems and the impact of larger PQC signatures on V2X communication. However, the impact of these larger PQC signatures on message transmission over realistic 5G NR-V2X sidelink channels has received limited attention. In addition, On-Board Units (OBUs) of vehicles are required to support V2X communication alongside other functions, such as infotainment and Advanced Driver Assistance Systems (ADAS). These functions share the vehicle's limited communication resources. Hence, efficient use of communication bandwidth is important for practical deployment. 
    
    To address this gap, in this paper, we evaluate the communication overhead of quantum-safe authentication for BSM dissemination over 5G NR-V2X PC5 Mode 2. The key contributions of this work are summarized as follows: 

\begin{itemize} 
    \item We evaluate the impact of PQC payload expansion ($300$ B, $900$ B, and $2,720$ B) on the dissemination of $10$ Hz SAE J2735 BSMs over 5G NR-V2X PC5 Mode 2.

    \item We measure and compare three communication metrics: Packet Reception Ratio (PRR), Packet Inter-Reception (PIR) time, and Radio Link Control (RLC) latency, across vehicle densities ranging from $9$ to $75$ vehicles.
    
    \item Our results show that FN-DSA-512 (Falcon-512) maintains communication performance closer to classical ECDSA P-256, while ML-DSA-44 (CRYSTALS-Dilithium2) introduces greater communication overhead, leading to increased congestion and delays.
\end{itemize}

\section{Related Works}
    Recent studies have investigated the feasibility of deploying post-quantum cryptography (PQC). In particular, several works focus on evaluating the computational and memory requirements of PQC algorithms on resource-constrained automotive hardware. For example, the authors in \cite{marchsreiter2026improving} investigate memory-efficient implementations of NIST PQC algorithms on AURIX automotive microcontrollers, while PQ-CAN \cite{conti2025pq} introduces a simulation setup to evaluate PQC performance under the computational and communication constraints of automotive Controller Area Network (CAN) networks. Similarly, the work \cite{lonc2023feasibility} benchmarks PQC algorithms for cooperative intelligent transportation systems (C-ITS) to assess their suitability for V2X security.

    Beyond computational benchmarking, several studies introduce authentication mechanisms to reduce PQC communication overhead in V2X networks. In \cite{hakeem2026q}, Q-Auth5G introduces a lightweight authentication mechanism that reduces repeated certificate transmission through a dual-beacon mechanism. Similarly, Twardokus et al. \cite{twardokus2024cryptography} propose a partially hybrid authentication scheme and certificate scheduling strategy to reduce bandwidth consumption in vehicle-to-vehicle communication. In addition, CHASM \cite{twardokus2026quantum} adopts a cross-layer approach that combines adaptive modulation and certificate distribution mechanisms to support quantum-resistant BSM authentication.

    More recently, the authors in \cite{abrar2026deployment} evaluate the communication impact of PQC signatures on C-V2X PC5 Mode 4 through transport-block analysis and network-level co-simulation. Although these studies provide important insights into PQC deployment in vehicular networks, further evaluation is needed to understand how larger quantum-safe signatures affect BSM dissemination under different traffic densities and autonomous resource selection conditions in 5G NR-V2X PC5 Mode 2. Unlike existing approaches, our work mainly focuses on the communication-level impact of quantum-safe authentication on periodic BSMs transmission, evaluating PRR, PIR time, and RLC latency under varying vehicle densities.
    
\section{System Model and Problem Formulation}
    In this section, we present the considered highway system model and formulate the impact of authentication overhead on sidelink communication reliability, information timeliness, and transmission latency.

\begin{figure} [!t]
    \centering
	\includegraphics[width=\linewidth]{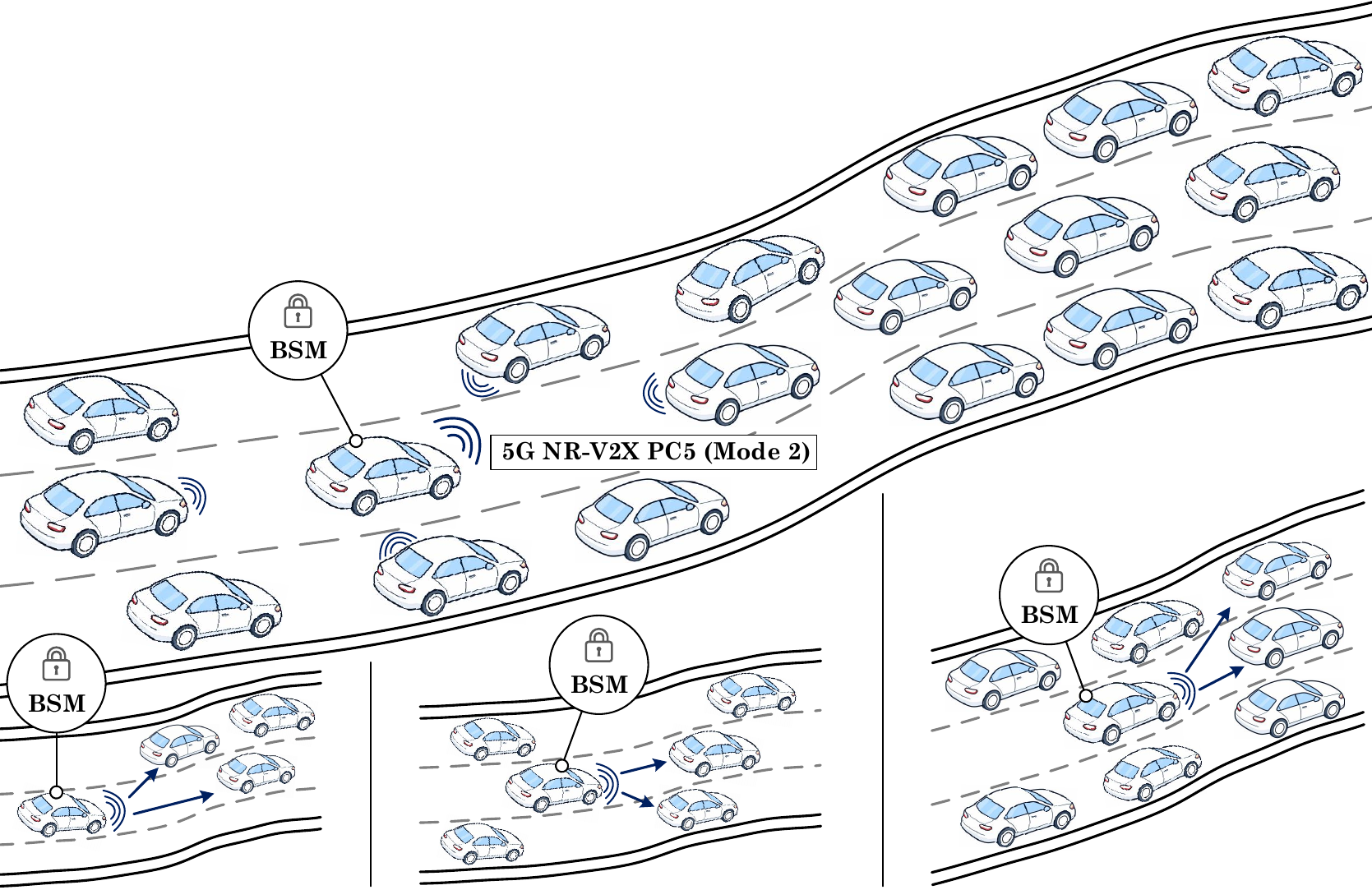}
	\caption{The considered highway scenario under varying vehicle densities.}
    \label{fig:system}
    \vspace{-1.36em}
\end{figure}
    
\subsection{System Model}
    We model a 3-lane one-way highway segment of length $L = 1,000$ m, as shown in Fig. \ref{fig:system}, populated by a set of connected vehicles $\mathcal{V} = \{v_1, v_2, \dots, v_N\}$, where the total number of vehicles vary across $N \in \{9, 27, 51, 75\}$. Within each lane, vehicles are uniformly spaced with a nominal inter-vehicle spacing of $d_s(N) = \frac{L}{(N/3) - 1} \in \{500.0, 125.0, 62.5, 41.67\}$ m, representing traffic conditions ranging from sparse free-flow to congested highway scenarios, as detailed in Table~\ref{tab:highway_density}.
    
    Each vehicle $v_i \in \mathcal{V}$ broadcasts periodic Basic Safety Messages (BSM) over the direct 5G NR-V2X PC5 sidelink interface operating in Mode 2 (autonomous distributed resource allocation without base station scheduling) at a standard frequency of $f = 10$ Hz (inter-arrival period $T_{\text{BSM}} = 100\text{ ms}$).
    
\subsection{Problem Formulation}
    For each BSM generated by vehicle $v_i$, the total application-layer payload size, denoted by $P_{\text{total}}(\mathcal{S})$, includes the baseline BSM payload $P_{\text{BSM}}$ and the cryptographic authentication overhead $P_{\text{sec}}(\mathcal{S})$ introduced by signature scheme $\mathcal{S}$, where $\mathcal{S} \in \{\text{ECDSA P-256}, \text{FN-DSA-512}, \text{ML-DSA-44}\}$:
\begin{equation} 
    P_{\text{total}}(\mathcal{S}) = P_{\text{BSM}} + P_{\text{sec}}(\mathcal{S}) \in \{300\text{ B}, 900\text{ B}, 2,720\text{ B}\}.
\end{equation}

    In 5G NR-V2X PC5 Mode 2, each vehicle autonomously performs sensing-based resource selection and selects sidelink transmission resources $\mathcal R_i \subseteq \mathcal R_{\text{pool}}$ within a resource selection window. With a fixed modulation and coding scheme (MCS) and sidelink resource configuration, larger $P_{\text{total}}(\mathcal S)$ may require additional Physical Resource Blocks (PRBs) or subchannels to accommodate a single Transport Block (TB). Consequently, the probability of successful packet decoding at a receiving vehicle $v_{j}$ located at distance $d_{i,j}$ from transmitter $v_{i}$ is determined by two interacting physical- and link-layer factors:
    
\begin{itemize}[leftmargin=*, labelsep=4pt]
    \item \textit{Distance-Dependent Path Loss and Fading:} At sparse vehicle densities (e.g., $N=9$, $d_s=500.0\text{ m}$), large inter-vehicle distances increase propagation loss and can reduce the received Signal-to-Interference-plus-Noise Ratio (SINR) below the decoding threshold $\gamma_{\text{th}}$.

    \item \textit{MAC-Layer Resource Contention and Reception Losses:} At high vehicle densities (e.g., $N=75$, $d_s=41.67\text{ m}$), larger cryptographic payloads $P_{\text{total}}(\mathcal{S})$ generally require more sidelink resources per TB, potentially increasing resource conflicts, co-channel interference, and half-duplex reception losses among neighboring vehicles.
\end{itemize}
    
    To quantify communication reliability across all transmitter-receiver pairs, the network-wide Mean Packet Reception Ratio (PRR) is formulated as:    
\begin{equation} 
\begin{aligned} 
    \mathrm{PRR}(N, \mathcal{S}) = \frac{1}{N(N-1)} \sum_{i=1}^{N} \sum_{\substack{j=1\\j\neq i}}^{N} \mathbb{P}\Big[ &\mathrm{SINR}_{i,j}\big(d_{i,j}, \mathcal{R}_i, \\ &\qquad \mathcal{R}_j\big) \ge \gamma_{\text{th}} \Big].
\end{aligned} 
\end{equation}

    To capture information timeliness and link-layer delay alongside reliability, we also evaluate the Mean Packet Inter-Reception (PIR) time and Radio Link Control (RLC) latency. For a transmitter–receiver pair $(v_i,v_j)$, $\mathrm{PIR}_{i,j}$ measures the elapsed time between two consecutive successfully received BSMs transmitted by $v_i$ and received by $v_j$, defined as: $\mathrm{PIR}_{i,j}^{(k)} = t_{\mathrm{rx},i\rightarrow j}^{(k)} - t_{\mathrm{rx},i\rightarrow j}^{(k-1)}.$ Here, $k$ indexes consecutive successful receptions. Hence, packet losses can cause the PIR to exceed the nominal BSM generation interval \(T_{\mathrm{BSM}}=100\text{ ms}\). 
    
    Meanwhile, $\mathrm{Latency}_{\mathrm{RLC}}$ captures the one-way link-layer delay from packet arrival at the transmitter's RLC buffer to successful delivery at the receiver's RLC entity, defined as: $\mathrm{Latency}_{\mathrm{RLC},i,j}^{(k)}=t_{\mathrm{rx,RLC},j}^{(k)}-t_{\mathrm{tx,RLC},i}^{(k)}.$

    Rather than applying a single Quality of Service (QoS) threshold to all traffic conditions, our aim is to explore how communication performance changes with vehicle density and signed BSM payload size. Specifically, we evaluate how cryptographic overhead \(P_{\mathrm{sec}}(\mathcal S)\) affects PRR, PIR, and RLC latency. We then compare the impact of different signature schemes on V2X communication, from the relatively smaller impact of FN-DSA-512 to the potentially greater performance degradation caused by ML-DSA-44.
    
\begin{table*}[!t]
    \centering
    \caption{Highway density and inter-vehicle spacing configuration.}
    \label{tab:highway_density}
    \begin{tabular}{p{2.3cm}|p{2.3cm}|p{3.3cm}|p{3cm}}
    \hline \hline
    \textbf{Total Vehicles ($N$)} & \textbf{Vehicles Per Lane} & \textbf{Inter-Vehicle Spacing ($d_{s}$)} & \textbf{Traffic Scenario} \\
    \hline

    9  & 3  & 500.0 m & Sparse free-flow \\
    \hline

    27 & 9  & 125.0 m & Moderate highway traffic \\
    \hline

    51 & 17 & 62.5 m & Heavy commuter traffic \\
    \hline

    75 & 25 & 41.67 m & Congested traffic \\
    \hline
    \end{tabular}
    \vspace{-1.36em}
\end{table*}
    
\section{Background on Cryptographic Schemes}
    In this section, we present an overview of the cryptographic schemes evaluated in this work.
    
\subsection{Classical ECDSA P-256}
    In this work, we consider ECDSA P-256 as the classical baseline. Its security relies on the hardness of the Elliptic Curve Discrete Logarithm Problem (ECDLP) over a prime finite field $\mathbb{F}_{p}$, defined by the Weierstrass curve $y^2 \equiv x^3 + ax + b \pmod p$.

\begin{itemize}[leftmargin=*, labelsep=4pt]
    \item \textit{Key Pair:} Each vehicle selects a private scalar $d \in_R [1, n-1]$ and computes its corresponding public key point $Q = d \cdot G = (x_Q, y_Q)$, where $G$ is the base point of prime order $n$.
    
    \item \textit{Signing:} For a given BSM, the sender computes the message digest \(h = \text{Hash}(P_{\text{BSM}})\), selects a fresh random nonce \(k \in_R [1, n-1]\), and computes the curve point \(R = k \cdot G = (x_R, y_R)\). The signature tuple ($r, s$) is then derived as: $r = x_R \pmod{n}, \quad s = k^{-1}(h + r \cdot d) \pmod{n}.$
\end{itemize}

\subsection{FN-DSA-512 (Falcon-512)}    
    FN-DSA-512 is the NIST standardization effort based on Falcon-512 (Fast-Fourier Lattice-based Compact Signatures over NTRU, a lattice-based cryptographic construction), with polynomial degree parameter $512$. Unlike ECDSA, its security relies on the hardness of lattice problems, particularly the NTRU lattice problem. Falcon-512 operates over the cyclotomic polynomial ring $R_q = \mathbb{Z}_q[x]/(x^{512}+1)$ with modulus $q = 12289$.
    
\begin{itemize}[leftmargin=*, labelsep=4pt]
    \item \textit{Key Relation:} The private trapdoor polynomials $f, g, F, G \in \mathbb{Z}[x]/(x^{512}+1)$ satisfy the NTRU relation, from which the public key polynomial $h \in R_q$ is derived:
    $f \cdot G - g \cdot F = q$ in $\mathbb{Z}[x]/(x^{512}+1)$, 
    $h = g \cdot f^{-1} \pmod q,$ where $f^{-1}$ denotes the multiplicative inverse of $f$ modulo $q.$
    
    \item \textit{Signing:} Using a random salt $\rho$, the BSM is hashed to a target polynomial $\mathbf{c} = \operatorname{HashToPoint}(P_{\text{BSM}} \parallel \rho) \in R_q$. Applying Fast Fourier Sampling (FFSampling) using the trapdoor basis, the signer computes a short vector pair $\mathbf{s} = (\mathbf{s}_1, \mathbf{s}_2)$ satisfying $\mathbf{s}_{1}+\mathbf{s}_{2}\cdot h=\mathbf{c}\pmod q$, subject to a Euclidean norm bound. The signature contains the salt $\rho$ and a compressed encoding of $\mathbf{s}_2$.
\end{itemize}

\subsection{ML-DSA-44 (CRYSTALS-Dilithium2)}    
    ML-DSA-44 stands for Module-Lattice-Based Digital Signature Algorithm. It is derived from CRYSTALS-Dilithium2 (Cryptographic Suite for Algebraic Lattices – Dilithium), which was selected by NIST for standardization and subsequently standardized under FIPS 204 at NIST Security Level 2. Its security is based on the hardness of the Module Learning With Errors (MLWE) and Module Short Integer Solution (MSIS) problems. It employs the Fiat-Shamir-with-aborts paradigm over the polynomial ring $R_q = \mathbb{Z}_q[x]/(x^{256}+1)$ with modulus $q = 8380417$ and module dimensions $(k,\ell) = (4,4)$.

\begin{itemize}[leftmargin=*, labelsep=4pt] 
    \item \textit{Key Relation:} Using a public matrix $\mathbf{A} \in R_q^{4 \times 4}$ and short secret vectors $\mathbf{s}_1, \mathbf{s}_2 \in R_q^4$, the intermediate vector $\mathbf{t}$ is constructed as: $\mathbf{t}=\mathbf{A}\mathbf{s}_{1}+\mathbf{s}_{2} \pmod q$.

    \item \textit{Signing:} The signer samples a masking vector $\mathbf{y} \in R_q^4$ and computes the commitment $\mathbf{w}_1 = \operatorname{HighBits}(\mathbf{A}\mathbf{y})$. The challenge seed is derived as $\tilde{c} = \operatorname{Hash}(P_{\text{BSM}} \parallel \mathbf{w}_1)$, from which a sparse challenge polynomial $c$ is generated. The response vector is computed as $\mathbf{z}=\mathbf{y}+c\cdot\mathbf{s}_{1}$. Rejection sampling enforces the required norm bounds, and a hint vector $\mathbf{h}$ is generated to enable reconstruction of the commitment's high bits, yielding the signature tuple $(\tilde{c},\mathbf{z},\mathbf{h})$.
\end{itemize}

    Table~\ref{tab:signature_comparison} summarizes their cryptographic parameter sizes and resulting total signed BSM payloads. It should be noted that under IEEE 1609.2 \cite{ieee_1609_2}, vehicles attach a compact certificate digest alongside the signature for periodic BSMs rather than transmitting the full public-key certificate on every $100$ ms packet, that is why the total signed BSM payload is dominated by the raw signature plus BSM and security headers.
 
\begin{table}[!t]
    \centering
    \caption{Summary of schemes and signed BSM payload.}
    \label{tab:signature_comparison}
    \footnotesize
    \begin{tabular}{p{1.55cm}|p{2.1cm}|p{1.15cm}|p{2.17cm}}
    \hline \hline
    \textbf{Scheme} &
    \textbf{Security Level} &
    \textbf{Raw Sig.} &
    \textbf{Total Signed BSM} \\
    \hline

    ECDSA &
    Classical (128-bit) &
    64 B &
    300 B \\
    \hline

    FN-DSA-512 &
    NIST Level 1 &
    666 B &
    900 B \\
    \hline

    ML-DSA-44 &
    NIST Level 2 &
    2,420 B &
    2,720 B \\
    \hline
    \end{tabular}
\end{table}

\begin{figure*}[!t]
    \centering
\begin{subfigure}[b]{0.32\textwidth}
    \centering
    \includegraphics[height=4.5cm]{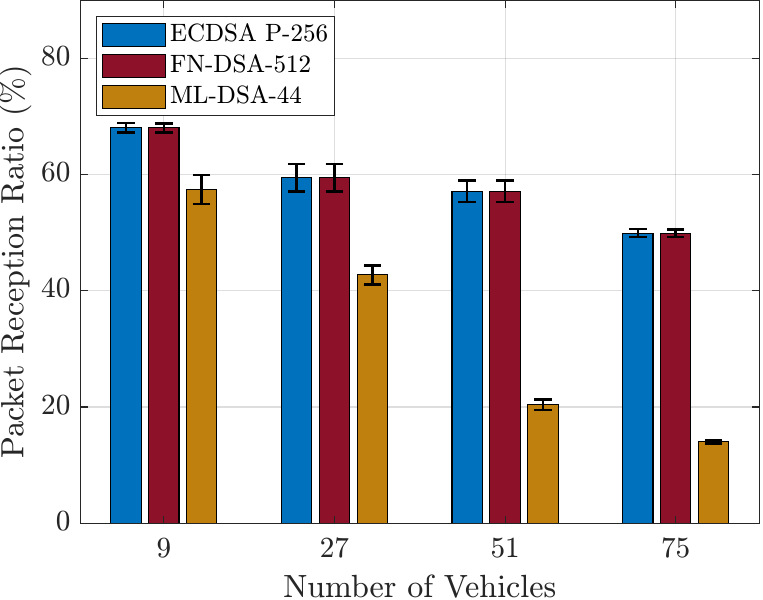}
    \caption{}
\end{subfigure}
\hfill
\begin{subfigure}[b]{0.32\textwidth}
    \centering
    \includegraphics[height=4.5cm]{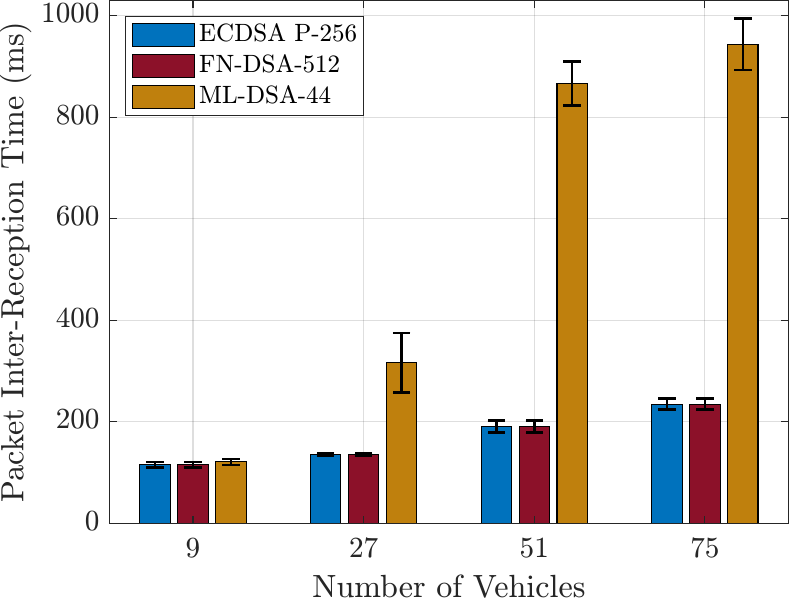}
    \caption{}
\end{subfigure}
\hfill
\begin{subfigure}[b]{0.32\textwidth}
    \centering
    \includegraphics[height=4.5cm]{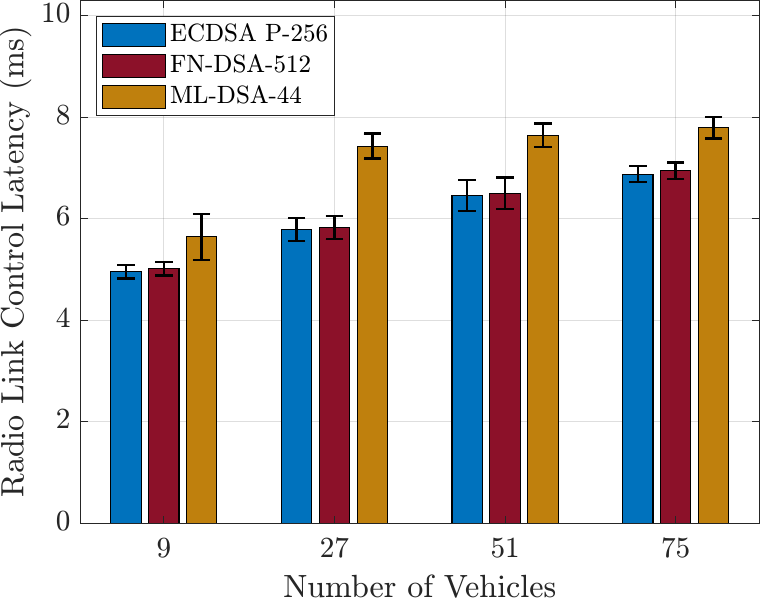}
    \caption{}
\end{subfigure}

    \caption{Results of 5G NR-V2X sidelink mean performance under classical and quantum-safe authentication overheads across varying vehicle densities: (a) Packet Reception Ratio, (b) Packet Inter-Reception Time, and (c) Radio Link Control Latency.}
\label{fig:results}
\vspace{-1.36em}
\end{figure*}

\section{Performance Evaluation and Results}
    In this section, we evaluate the communication performance under classical and quantum-safe signature schemes under different traffic densities and authentication payload sizes.
    
\subsection{Simulation Setup}
    We utilize an integrated simulation setup based on ns-3.42 \cite{misc2} and 5G-LENA \cite{patriciello2019e2e,koutlia2022calibration,ali20213gpp}, with the physical layer parameters listed in Table \ref{tab:simulation_parameters}. The evaluation compares classical ECDSA P-256 with two NIST-selected lattice-based PQC signature schemes: FN-DSA-512 (Falcon-512) and ML-DSA-44 (CRYSTALS-Dilithium2). All schemes are tested under different vehicle densities in a three-lane highway scenario.

    In particular, we consider four vehicle densities ($N \in 9, 27, 51, 75$) and three authentication configurations, corresponding to total signed BSM payload sizes of $300$, $900$, and $2,720$ bytes. All reported results are presented as the arithmetic mean $\pm$ standard deviation over five independent simulation runs. Finally, communication performance is assessed for Mean Packet Reception Ratio (PRR), Mean Packet Inter-Reception (PIR) time, and Radio Link Control (RLC) latency. 
    
\begin{table}[!t]
    \centering
    \caption{5G NR-V2X simulation parameters.}
    \label{tab:simulation_parameters}
    \begin{tabular}{p{3.1cm}|p{4.1cm}}
    \hline \hline
    \textbf{Parameter} & \textbf{Value} \\
    \hline

    Carrier Frequency & $5.89\text{ GHz}$ \\
    \hline

    Channel Bandwidth & $40\text{ MHz}$ \\
    \hline

    Numerology ($\mu$) & $0$ \\
    \hline

    Subcarrier Spacing (SCS) & $15\text{ kHz}$ \\
    \hline

    Transmission Power & $23\text{ dBm}$ \\
    \hline

    MCS Configuration & Fixed MCS 14 \\
    \hline

    BSM Frequency & $10$ Hz ($100$ ms interval) \\
    \hline

    Resource Allocation Mode & 5G NR-V2X Sidelink PC5 Mode 2 \\
    \hline
    \end{tabular}
\end{table}

\subsection{Packet Reception Ratio (PRR)}
    Fig.~\ref{fig:results}(a) presents the mean PRR across the evaluated vehicle densities. ECDSA P-256 and FN-DSA-512 achieve nearly the same packet reception performance across all traffic conditions. At $9$ vehicles, their PRRs are $68.088$\% and $68.069$\%, respectively. As the number of vehicles increases to $75$, their PRRs decrease to $49.956$\% and $49.949$\%, respectively. In contrast, ML-DSA-44 has a much lower PRR at all vehicle densities, decreasing from $57.467$\% at $9$ vehicles to $14.014$\% at $75$ vehicles. At the highest vehicle density, ML-DSA-44 has $71.95$\% lower PRR than ECDSA P-256.

    The performance gap becomes larger as vehicle density increases. At $51$ vehicles, ML-DSA-44 achieves a PRR of only $20.387$\%, compared with $57.164$\% for ECDSA P-256. These results show that the 2,720 byte combined payload causes severe MAC-layer congestion in PC5 Mode 2. In contrast, increasing the total BSM size from $300$ to $900$ bytes with FN-DSA-512 results in almost no PRR reduction compared with the classical baseline. With the configured $40$ MHz channel bandwidth and fixed MCS 14, the $900$ byte FN-DSA-512 packet can be transmitted efficiently within the baseline sidelink subchannel allocation, without requiring excessive additional subchannels. However, the $2,720$ byte ML-DSA-44 payload requires more contiguous Physical Resource Blocks (PRBs) per Transport Block (TB). This increases resource usage in the PC5 Mode 2 sensing resource pool and can lead to more packet collisions and half-duplex losses.

\subsection{Packet Inter-Reception (PIR) Time}
    Fig.~\ref{fig:results}(b) shows the mean PIR for the three authentication configurations, where ECDSA P-256 and FN-DSA-512 maintain nearly the same packet reception intervals across all vehicle densities. At $75$ vehicles, their mean PIR values are $234.680$ ms and $234.551$ ms, respectively. In contrast, ML-DSA-44 shows a notable increase in PIR as vehicle density rises. Its mean PIR increases from $120.585$ ms at 9 vehicles to $316.154$ ms at $27$ vehicles, $866.677$ ms at 51 vehicles, and $943.951$ ms at $75$ vehicles. At the highest vehicle density, this represents an approximately $302.23$\% increase compared with ECDSA P-256.
    
    The PIR results provide additional information to the PRR analysis by showing how frequently neighboring vehicles receive updated BSMs. While PRR measures the average percentage of successfully received packets, PIR measures the time between consecutive successful packet receptions. With a nominal BSM transmission rate of 10 Hz ($T_{\text{BSM}} = 100\text{ ms}$), a mean PIR close to 1 second under ML-DSA-44 indicates long gaps between received safety messages. This suggests that neighboring vehicles may miss consecutive BSMs, which can reduce cooperative situational awareness in dense traffic.
    
\subsection{Radio Link Control (RLC) Latency}
    Fig.~\ref{fig:results}(c) shows the mean RLC latency at the four vehicle densities. RLC latency increases moderately with vehicle density for all three authentication schemes. For ECDSA P-256, latency increases from $4.955$ ms at 9 vehicles to $6.878$ ms at 75 vehicles. FN-DSA-512 shows a similar trend, increasing from $5.017$ ms to $6.944$ ms. In comparison, ML-DSA-44 has higher RLC latency at all vehicle densities, increasing from $5.642$ ms at 9 vehicles to $7.794$ ms at 75 vehicles. At 27 vehicles, its latency reaches $7.430$ ms, which is $28.41$\% higher than ECDSA P-256. 
    
    However, this difference decreases to $13.32$\% at $75$ vehicles. Since 5G NR-V2X sidelink broadcasts do not use Hybrid Automatic Repeat Request (HARQ) retransmissions, packets that fail due to transmission errors or collisions are not retransmitted through HARQ. Also, the reported RLC latency considers successfully delivered packets. Therefore, packets that are lost at the PHY/MAC layers do not contribute to the measured RLC latency. Thus, successful ML-DSA-44 packets remain below 10 ms RLC latency, despite lower PRR and higher PIR due to collisions.
    
\subsection{Implications for Vehicle Safety and OBU Design}
    These results highlight an important trade-off in designing PQC-enabled vehicle OBUs. Although mean RLC latency remains below 8 ms for all schemes, ML-DSA-44 causes a nearly ten-fold increase in PIR at high vehicle density, creating long gaps between received BSMs that may affect time-critical ADAS applications, such as forward collision warning and emergency electronic brake light. In contrast, FN-DSA-512 maintains performance close to ECDSA P-256 without requiring additional physical-layer bandwidth, making it a promising option for quantum-safe V2X communication, especially with hardware-accelerated signature verification.

    In summary, larger authentication payloads can affect the delivery of safety messages in 5G NR-V2X networks, where larger packets require more radio resources and may increase interference and resource competition as vehicle density grows. However, this study does not directly measure resource usage, retransmissions, or the specific causes of packet loss. Hence, further PHY/MAC-layer measurements are needed to identify the causes of performance degradation.
    
\section{Technical Countermeasures}
    The aforementioned results present a key trade-off for quantum-safe authentication in safety-critical V2X communications. Although lattice-based post-quantum cryptography (PQC) protects against quantum attacks, the large size of digital signatures essentially increases packet overhead and can reduce the reliability and increase the delay of sidelink communication, especially in dense traffic. In particular, FN-DSA-512 works within the available capacity of existing 5G NR-V2X sidelink communication, while ML-DSA-44 causes substantial channel congestion as vehicle density increases.

    To support the use of different PQC schemes, the following approaches might be considered:

\begin{itemize}[leftmargin=*, labelsep=4pt]
    \item \textit{Certificate Omission and Hybrid Symmetric Key Establishment:} Under IEEE 1609.2 security profiles, including full PQC public keys (897 B to 1,312 B) along with signatures in every 10 Hz BSM would further increase sidelink congestion. Instead, vehicles might consider using compact 8-byte certificate digests (\texttt{HashedId8}) during regular BSM transmission and send full PQC certificates only during initial neighbor discovery or when required by a handshake. In addition, to reduce the 2,420-byte signature overhead per packet of ML-DSA-44, vehicles could use PQC signatures periodically to authenticate lightweight symmetric group keys. This approach can possibly reduce the authentication tag size in each BSM.

    \item \textit{Congestion-Aware Adaptive BSM Beaconing and MCS Scaling:} Instead of using a fixed 10 Hz BSM transmission rate and a fixed modulation scheme, vehicle OBUs could use Channel Busy Ratio (CBR) feedback in 5G NR-V2X to adjust transmission parameters based on channel conditions. On the other hand, when vehicle density becomes high, vehicles can use a higher Modulation and Coding Scheme (MCS), if the link SINR is sufficient. In particular, a higher MCS could reduce the number of Physical Resource Blocks (PRBs) required for transmitting each Transport Block. Vehicles may also reduce non-critical BSM rates during stable driving conditions to ease channel congestion.

    \item \textit{Dedicated Cryptographic Acceleration in OBUs:} Consumer vehicle platforms have strict limits on heat, cost, and processing time. Hence, adding dedicated Number Theoretic Transform (NTT) and Fast Fourier Transform (FFT) hardware accelerators to automotive telematics control units could support on reducing the signature verification time. This could allow vehicles to verify PQC signatures more quickly while also meeting the timing requirements of over-the-air communication.
\end{itemize}

\section{Conclusion}
    In this paper, we have investigated the impact of quantum-safe authentication overhead on the communication performance of 10 Hz SAE J2735 Basic Safety Messages (BSMs) dissemination over 5G NR-V2X direct sidelink (PC5 Mode 2). Using ns-3.42 and 5G-LENA, we have compared ECDSA P-256 with two Post-Quantum Cryptography (PQC) signature schemes, FN-DSA-512 (Falcon-512) and ML-DSA-44 (CRYSTALS-Dilithium2), in three-lane highway scenarios with 9 to 75 vehicles. Our results show that FN-DSA-512 achieves reliability and timeliness comparable to classical ECDSA, with a PRR of $49.95$\% and a PIR of $234.55$ ms at 75 vehicles. In contrast, ML-DSA-44 introduces substantial MAC-layer congestion, reducing PRR to $14.01$\% and increasing PIR to $943.95$ ms. The findings offer useful insights for automotive manufacturers and consumer electronics developers that indicate FN-DSA-512 can be integrated into high-frequency 5G NR-V2X safety messaging without increasing physical-layer bandwidth requirements.
    
    Several directions remain for future investigation. These include instrumenting PHY/MAC traces to separate half-duplex and collision-related losses, evaluating cross-layer techniques such as certificate omission with symmetric authentication using PQC-established keys and Channel Busy Ratio (CBR)-based adaptive BSM beaconing and Modulation and Coding Scheme (MCS) scaling, and assessing hardware-accelerated signature verification on on-board units.

\section*{Acknowledgements}
    This work was supported by the National Research Foundation of Korea (NRF) grant funded by the Korea government (MSIT) (No. RS-2024-00463802).

\ifCLASSOPTIONcaptionsoff
  \newpage
\fi

\bibliographystyle{IEEEtran}
\bibliography{bibliography}

\end{document}